# Tunneling ferroelectric resistance

Hongxu Duan[1]†, Bo Liu[1]†, Tai Min[1,2,3,4]*, Yiqing Wang[5], Yihao Zhao[1], Shukai Feng[1], Junying Zhang[6], Feiyan Hou[1], Xue Zhou[1], Yajie Luo[1], Tianyu Li[2], Jiangjing Wang[6], Xuegang Chen[7], Lina Liu[1], Dazhi Hou[8]*, Zhenyu Zhang[9], Ke Xia[5]*, Tao Li[1,4]*

[1]Center for Spintronics and Quantum Systems, State Key Laboratory for Mechanical Behavior of Materials, School of Materials Science and Engineering, Xi'an Jiaotong University, Xi’an, Shaanxi 710049, China.

[2]School of Advanced Manufacturing Engineering, Nanjing University, Suzhou 215163, China.

[3]State Key Laboratory of Solid State Microstructures, Nanjing University, Nanjing 210093, China.

[4]FZU-Jinjiang Joint Institute of Microelectronics, Jinjiang Campus, Fuzhou University, Jinjiang 362200, China.

[5]School of Physics, Southeast University, Nanjing 211189, China.

[6]Center for Alloy Innovation and Design (CAID), State Key Laboratory for Mechanical Behavior of Materials, Xi'an Jiaotong University, Xi'an, China.

[7]Center of Free Electron Laser and High Magnetic Field, State Key Laboratory of Opto-Electronic Information Acquisition and Protection Technology, Anhui Provincial Key Laboratory of Magnetic Functional Materials and Devices, Anhui University, Hefei 230601, China.

[8]International Center for Quantum Design of Functional Materials (ICQD), Hefei National Research Center for Physical Sciences at the Microscale, University of Science and Technology of China, Hefei 230026, China

[9]International Center for Quantum Design of Functional Materials (ICQD) and Hefei National Laboratory, University of Science and Technology of China, Hefei, Anhui 230026, China

*Corresponding authors. Email: tai.min@nju.edu.cn (T.M.); dazhi@ustc.edu.cn (D.H.); kexia@seu.edu.cn (K.X.); taoli66@xjtu.edu.cn (T.L.).

†These authors contributed equally to this work.

## Abstract:

The magnetic tunnel junction is the functional element of commercialized spintronic memories, but switching the ferromagnetic electrode requires large spin-polarized currents. A ferroelectric counterpart, switching the ferroelectric electrode by an electric field, would cut this energy cost, yet it has remained out of reach because ferroelectricity and metallic conduction were long considered mutually exclusive. Using $NdNiO_3$ thin films that are metallic yet ferroelectrically switchable, we realize this device class: two metallic ferroelectric electrodes separated by an ultrathin insulating barrier. Switching the polarization of one electrode relative to the other yields a tunneling ferroelectric resistance exceeding 7,000% at room temperature, more than two orders of magnitude beyond the magnetic tunnel junction record. It also exhibits extrapolated ten-year data retention with switching current densities orders of magnitude below those of magnetic memories. The junction thus combines giant resistance difference with low-energy operation, enabling next-generation dense nonvolatile memory and in-memory computing.

The rise of data-intensive artificial intelligence has made the energy cost of storing and accessing data, not computation itself, the binding constraint on modern computing, placing nonvolatile memory at the center of efforts to build more efficient hardware(*1*). Its most mature embodiment is the magnetic tunnel junction, which has reached volume commercial production in magnetic random-access memory and continues to scale into embedded and standalone applications(*2*). In a magnetic tunnel junction, two ferromagnetic metal layers separated by a thin insulating barrier show low resistance when their magnetizations are parallel and high resistance when antiparallel, storing an electrically readable bit, i.e., an effect known as tunneling magnetoresistance (TMR) (*3, 4*). Beyond memory, it also enables hard-disk read heads, magnetic-field sensors, and emerging in-memory and neuromorphic computing architectures(*5-7*).

Despite its successful applications, the efficiency of the magnetic tunnel junction is fundamentally limited by how it is written: its state is set by magnetization, which must be reversed by driving a large electrical current through the junction. Such origin of the write energy remains the central bottleneck of magnetic memory (*8, 9*). Setting the state instead by electric polarization would replace the magnetic order parameter with an electric one, yielding a tunnel junction written by voltage alone and immune to disturbance by external magnetic fields. Such all-electric operation would minimize the write-current, directly relieving the energy constraint that motivates the search for more efficient memory. Yet this ferroelectric analog of the magnetic tunnel junction has remained out of reach for a fundamental reason: it demands electrodes that are simultaneously ferroelectric and electrically conducting, a combination long considered incompatible, because the free carriers of a metal screen the electric dipoles that define ferroelectricity (*10, 11*).

We recently showed that ultrathin epitaxial $NdNiO_3$ films combine metallicity with ferroelectricity through reduced dimensionality and nonuniform electronic charge ordering, retaining a switchable, remanent polarization in the conducting state (*12*). These films supply the missing ingredient for a ferroelectric counterpart of the magnetic tunnel junction: a “metallic ferroelectric/thin insulating barrier/metallic ferroelectric” stack. Here we build such a device from $NdNiO_3/LaAlO_3/NdNiO_3$ heterostructures and demonstrate a giant tunneling ferroelectric resistance (TFR), the ferroelectric counterpart of TMR. In this device structure, the metallic ferroelectric $NdNiO_3$ layers serve as independent electrodes separated by a passive $LaAlO_3$ insulating barrier, so that the polarization of the metallic electrodes, rather than the magnetization of ferromagnets, sets the junction resistance.

## Design of metallic ferroelectric-based tunnel junction

In terms of structure, a magnetic tunnel junction consists of two ferromagnetic layers separated by a thin insulating barrier (Fig. 1, A and B). Realizing the TFR junction rests on a single design principle: using the ferroelectric metal itself as the active resistance-setting electrodes (Fig. 1C), in the role played by the ferromagnetic electrodes in a magnetic tunnel junction, rather than as the insulating barrier in a conventional ferroelectric tunnel junction. This architecture offers a structural advantage that decouples the two functional roles that are inextricably linked in conventional ferroelectric tunnel junctions. The metallic electrodes carry the ferroelectric switching function, while the passive barrier independently governs tunneling transmission through its thickness and composition. Consequently, the read current, write voltage, and retention can, in principle, be optimized independently, allowing the tunneling current magnitude to be freely adjusted by varying the barrier thickness without perturbing the ferroelectric switching properties of the electrodes. This decoupling resolves a fundamental dilemma in conventional ferroelectric tunnel junctions: increasing the ferroelectric barrier thickness to stabilize polarization inevitably suppresses the tunneling current, and vice versa(*13*). The decoupling in the new design leaves ample room to improve the TFR systematically through barrier engineering.

Mechanistically, by analogy with the working principle of the magnetic tunnel junction, in which the parallel and antiparallel magnetization configuration of the two electrodes sets the low and high resistance states, respectively (Fig. 1, A and B), the resistance of the TFR junction is expected to be set by the relative polarization orientation of the two ferroelectric electrodes. We developed an analytical model (Fig. 1D, supplementary text) of coherent electron propagation through the insulating barrier between the two metallic ferroelectric electrodes, in which interfacial local charge sets the potential, and the relative polarization of the electrodes selects the transport regime. In the antiparallel configuration (head-to-head/tail-to-tail) (left panel in Fig. 1D), the two interfaces carry like-signed local polarization charge, giving a symmetric barrier of equal height $\varphi_{\text{on}}$ at the two interfaces, across which the evanescent wavefunction tails overlap coherently, analogous to molecular-orbital bonding, to form an extended state spanning the barrier. Specific channels then reach transmission eigenvalues ($T_{\text{res}}$) approaching unity, making the barrier nearly transparent at the resonant energies(*14*). Because conduction proceeds through this delocalized state rather than by decay across the barrier, the ON current is nearly thickness-independent (as verified experimentally below). In the parallel configuration (head-to-tail/tail-to-head) (right panel in Fig. 1D), oppositely signed interfacial charge makes the two interfacial barriers unequal ($\varphi_{\text{on}}$ and $\varphi_{\text{off}}$). This tilts the profile, breaks the symmetry, and destroys the extended state. Transport reverts to direct tunneling (Simmons model)(*15*), for which the tunneling current decays with barrier thickness, yielding the high-resistance OFF state.

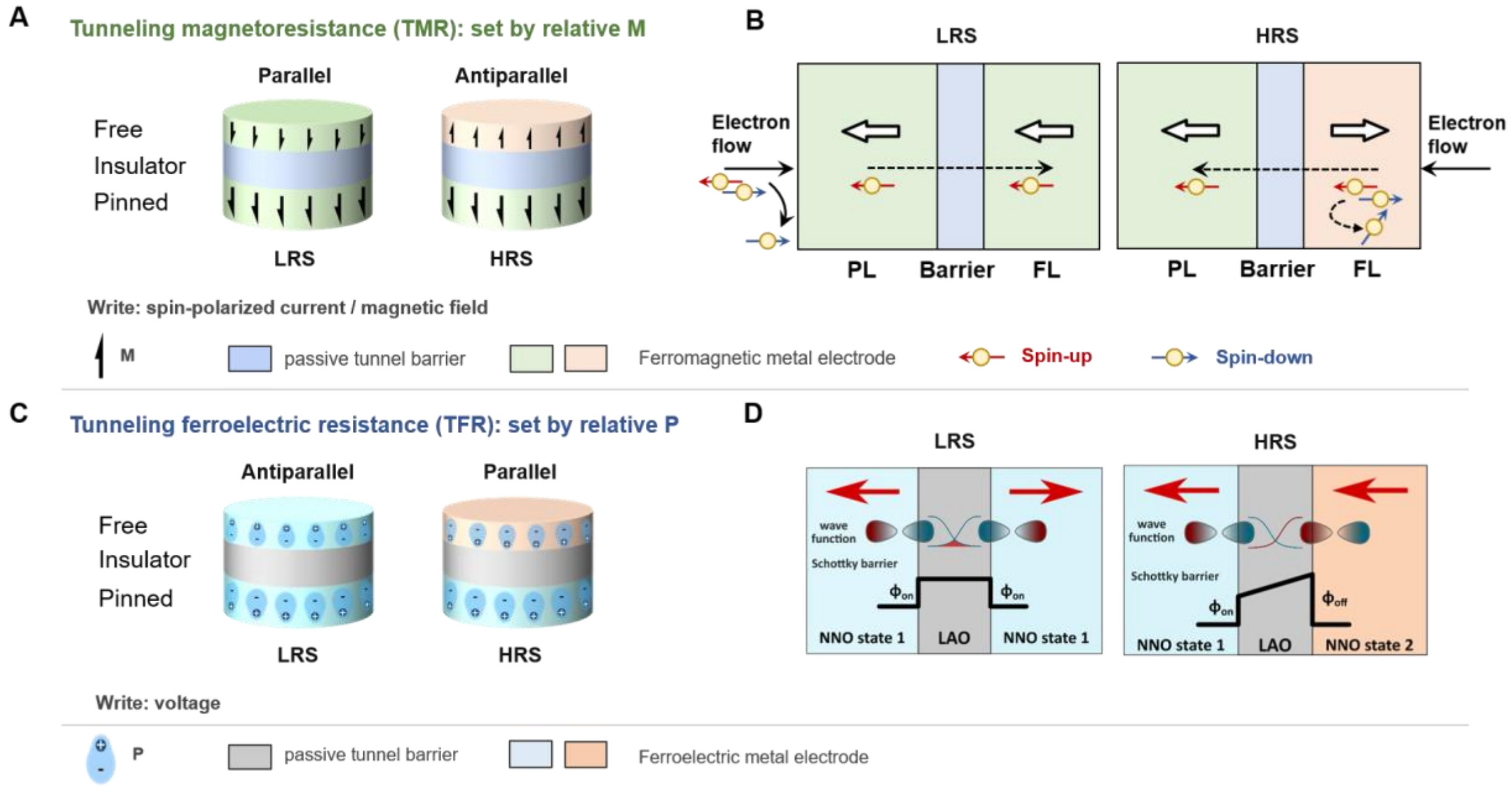

**Fig. 1. Design concept and proposed tunneling mechanism of the TFR junction.** **(A)** The magnetic tunnel junction, shown for reference: two ferromagnetic-metal electrodes separated by a passive tunnel barrier, written by a spin-polarized current. The parallel magnetization

configuration is the low-resistance state (LRS), and the antiparallel configuration is the high-resistance state (HRS). **(B)** Spin-dependent transport that produces the contrast: parallel magnetizations leave the majority-spin channel open across the barrier, whereas antiparallel alignment closes it. **(C)** The proposed TFR junction: two metallic ferroelectric $NdNiO_3$ functional electrodes separated by a passive $LaAlO_3$ insulating barrier and written by voltages. The resistance assignment is inverted relative to the magnetic tunnel junction, with the antiparallel polarization configuration giving the LRS and the parallel configuration the HRS. (**D**) Schematic of the proposed tunneling mechanism, with wavefunction alignment coupled to a ferroelectricity-dependent interfacial barrier. In the antiparallel configuration (left), the two $NdNiO_3/LaAlO_3$ (NNO/LAO) interfaces carry like-signed polarization charge, so the interfacial barrier is symmetric (height $\varphi_{on}$ on both sides) and the interfacial wavefunctions overlap coherently into an extended state spanning the barrier, giving the LRS. In the parallel configuration (right), the interfacial charges have opposite signs. The two barriers become unequal ($\varphi_{on}$ and $\varphi_{off}$) and the profile tilts, destroying the extended state and leaving direct tunneling, hence leading to the HRS.

## Atomic structure of the tunnel junction

To implement the designed TFR junction, we grew epitaxial $LaAlO_3$-cap/$NdNiO_3$-thin/$LaAlO_3$-tunnel/$NdNiO_3$-thick heterostructures on (001)-oriented $LaAlO_3$ single-crystal substrates by ozone-assisted pulsed laser deposition (fig. S1). The bottom $NdNiO_3$ layer, in direct contact with the substrate, is deliberately made thicker, giving it higher conductivity and a larger coercive voltage than the top thin $NdNiO_3$ layer (fig. S2). The thick layer therefore acts as the conducting, polarization-pinned electrode, while the thin layer serves as a free electrode whose polarization can be reversed by an applied electric field independently. The intervening ultrathin $LaAlO_3$ layer serves as a passive tunnel barrier, and a fixed-thickness $LaAlO_3$ cap layer isolates the metallic ferroelectric $NdNiO_3$ from the Ti/Au top electrical contact used for electrical measurements.

Cross-sectional high-angle annular dark-field scanning transmission electron microscopy (HAADF-STEM, Fig. 2A) reveals a highly crystalline epitaxial stack with atomically sharp interfaces, which are essential for minimizing carrier scattering and ensuring efficient tunneling transport(*14*). The $NdNiO_3$ films grow coherently on $LaAlO_3$ with a low lattice mismatch and show negligible dislocations or stacking faults. Energy-dispersive X-ray spectroscopy (EDS) mapping (Fig. 2B) shows a uniform elemental distribution, indicating negligible chemical interdiffusion across the functional layers. Higher-magnification HAADF-STEM images of the $LaAlO_3$-tunnel and $NdNiO_3$-thick layers (Fig. 2C) confirm atomic arrangements consistent with their bulk structures, and fast Fourier transforms (FFTs) of these images display the principal Bragg spots of the perovskite lattice. Crucially, the FFT of the $NdNiO_3$-thick layer also shows secondary half-order spots, the signature of oxygen-octahedral rotations, consistent with the $a^-a^-c^+$ tilt pattern characteristic of orthorhombic $NdNiO_3$(*11*).

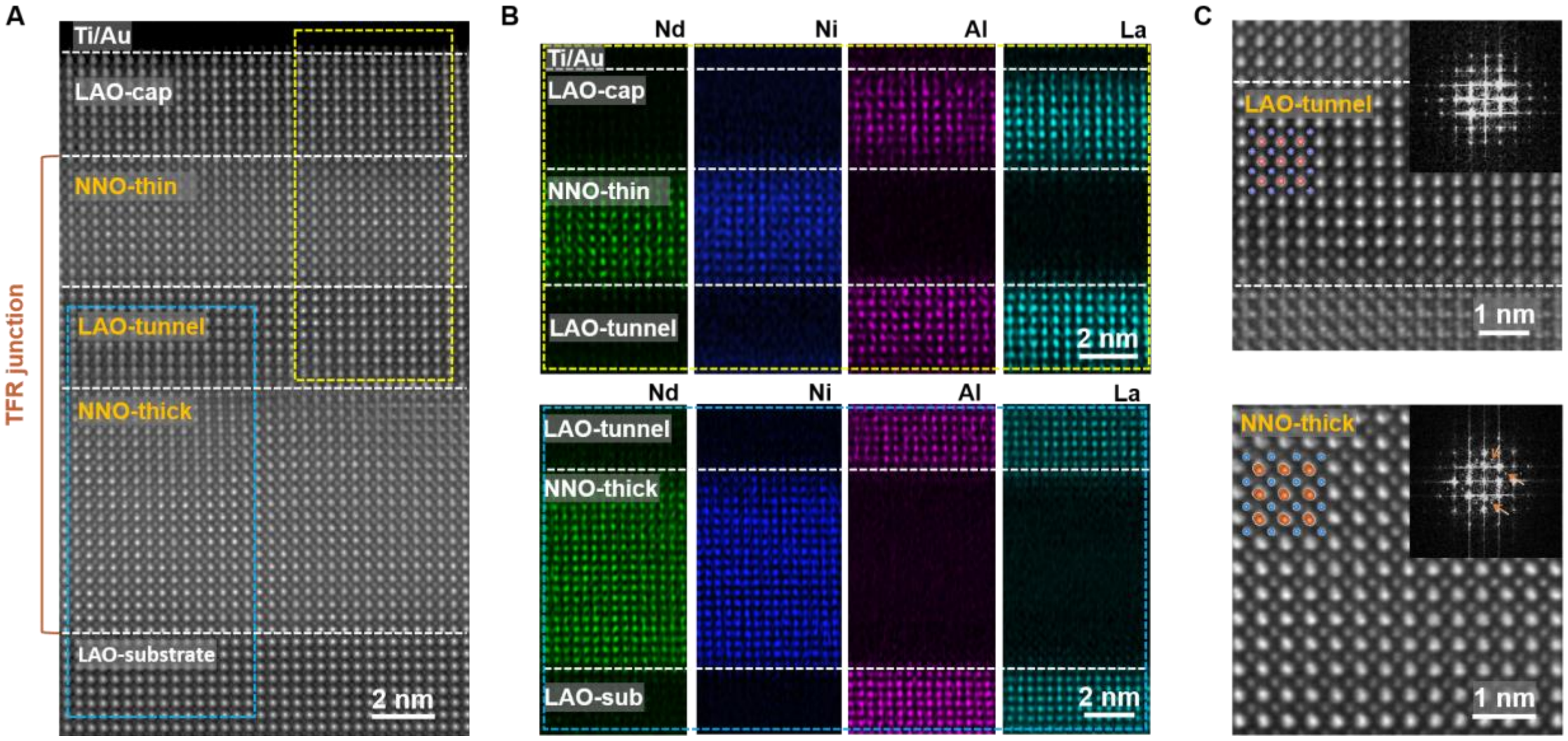

**Fig. 2. Atomic structural characterization of a TFR junction. (A)** Representative cross-sectional HAADF-STEM image of the complete stack, from the $LaAlO_3$ substrate through the $NdNiO_3$-thick, $LaAlO_3$-tunnel, $NdNiO_3$-thin, and $LaAlO_3$-cap layers to the Ti/Au contact. The bracket marks the TFR junction and the dashed boxes mark the regions mapped in (B). **(B)** Corresponding elemental mapping of Nd, Ni, Al, and La for the upper (yellow box) and lower (blue box) regions, showing precise chemical composition and minimal elemental migration at the heterointerfaces. **(C)** Enlarged HAADF-STEM images of the $LaAlO_3$-tunnel and the $NdNiO_3$-thick layer, respectively, with the atomic structures of bulk $LaAlO_3$ and $NdNiO_3$ mapped on the images. The FFT patterns are placed in the top-right corner. The arrows in the $NdNiO_3$-thick pattern mark the half-order spots possibly produced by oxygen octahedral rotations.

## TFR device performance

To evaluate the tunneling behavior of the TFR junction, we performed room-temperature current–voltage (*I-V*) sweeps. The *I-V* curves (Fig. 3A) show pronounced hysteresis with prominent switching transitions, suggesting that the tunneling current should be modulated by the electrode polarization. Write pulses of +2 V and −3 V deterministically set the device into its high-resistance (HRS/OFF) and low-resistance (LRS/ON) states, respectively, giving a TFR defined as $(R_{OFF} - R_{ON})/R_{ON}$ exceeding 7,000 % at room temperature. Read at ±0.1 V, the two states are separated so widely that, on a linear current scale, the OFF-state current is indistinguishable from zero (Fig. 3B). When plotted logarithmically, the same data give a TFR of 7,162 % for the junction shown (Fig. 3C). This enormous resistance contrast translates directly into fast read speed. Because memory readout relies on resolving the current difference between two resistance states, the exceptionally large TFR provides a vastly enhanced initial sensing margin, which should allow the two states to be discriminated far earlier in the sensing transient than with magnetic tunnel junctions, whose TMR ratios lie well below even the ~630% laboratory record (*9, 16, 17*). Additionally, remanent resistance-voltage (*R-V*) loops (Fig. 3D), acquired with the pulsed protocol described in fig. S3A, reveal robust bistability: two well-defined remanent states reversed by coercive voltages of approximately +1 V and −2 V. Switching between the ON and OFF states is fully reversible and reproducible over repeated cycles, establishing the nonvolatile character of the device. From the *I-V* characteristics, the write power density is estimated to be on the order of $10^{-1}$~$10^{1}$ W $cm^{-2}$ for the TFR junction, obtained as the product of the applied voltage and write current density. This is orders of magnitude lower than that of magnetic tunnel junction devices, the power density of which is minimally on the order of $10^{4}$~$10^{5}$ W $cm^{-2}$ observed in voltage-assisted switching devices(*18, 19*). Benchmarked against reported magnetic tunnel junctions and ferroelectric tunnel junctions in the plane of write current density versus operating voltage (Fig. 3G, Table S1), the TFR junction lies well below both families: it switches at write current densities of ~$10^{-1}$–$10^{2}$ A $cm^{-2}$, at least five orders of magnitude below the ~$10^{6}$–$10^{8}$ A $cm^{-2}$ required to switch magnetic tunnel junctions by spin-transfer torque, and at least two orders of magnitude below reported ferroelectric tunnel junctions, at an operating voltage of only a few volts.

To further assess uniformity and reproducibility, we measured additional TFR junctions with a fixed $LaAlO_3$ barrier thickness across the substrate, which demonstrate similar functional behaviors (fig. S4). We also increased the $LaAlO_3$ tunnel-barrier thickness, where the thickness dependence confirms that the device resistance is set by quantum-mechanical tunneling through the $LaAlO_3$ barrier rather than by the ohmic conductance of the metallic $NdNiO_3$ electrodes (fig. S5). The OFF-state current decays nearly with barrier thickness, the canonical signature of direct tunneling, whereas the ON-state current is nearly thickness-independent. This contrast is itself diagnostic: an ohmic short would scale with thickness in neither state, and conventional direct tunneling would scale in both, yet here only the OFF state does. The thickness-insensitive ON state therefore cannot be explained by the standard direct-tunneling picture and requires a distinct transport mechanism that we propose as a resonant-tunneling-dominated configuration.

Beyond a large and well-defined TFR window, a viable nonvolatile memory must retain its programmed state for years and survive prolonged write/erase cycling. Retention was evaluated experimentally over up to $10^{5}$ s at room temperature (Fig. 3E). Both the ON and OFF states remain stable, exhibiting negligible resistance drift throughout the measurement window. Under log-linear extrapolation, the TFR window is projected to retain approximately 63 % at 10 years, meeting the industry benchmark for ten-year retention. Endurance testing (Fig. 3F), performed using the pulsed protocol described in fig. S3B, demonstrates that the device withstands more than $10^{6}$ switching cycles without hard dielectric breakdown while maintaining a clearly resolved memory window. Although the ON- and OFF-state resistances drift upward at comparable rates during cycling, possibly due to slow interfacial charge trapping, the TFR is nearly preserved throughout. At the proof-of-concept stage, this endurance already exceeds the typical write/erase lifetime of commercial NAND flash (~$10^{5}$ cycles)(*20*). Notably, the device shows no wake-up behavior commonly observed in Hf-based ferroelectrics (*21*), which we attribute to the comparatively small electric field sustained by the $NdNiO_3$ layers, promoting both structural and polarization stability. The TFR junction combines the all-electric, low-current write path of ferroelectric and resistive memories with a read window more than two orders of magnitude larger than that of the magnetic tunnel junction. Its endurance, demonstrated to be $>10^{6}$ cycles, is an early-stage figure rather than a fundamental limit. The memory window is preserved throughout cycling, and the absolute resistance drift is of the kind routinely managed by reference-cell sensing.

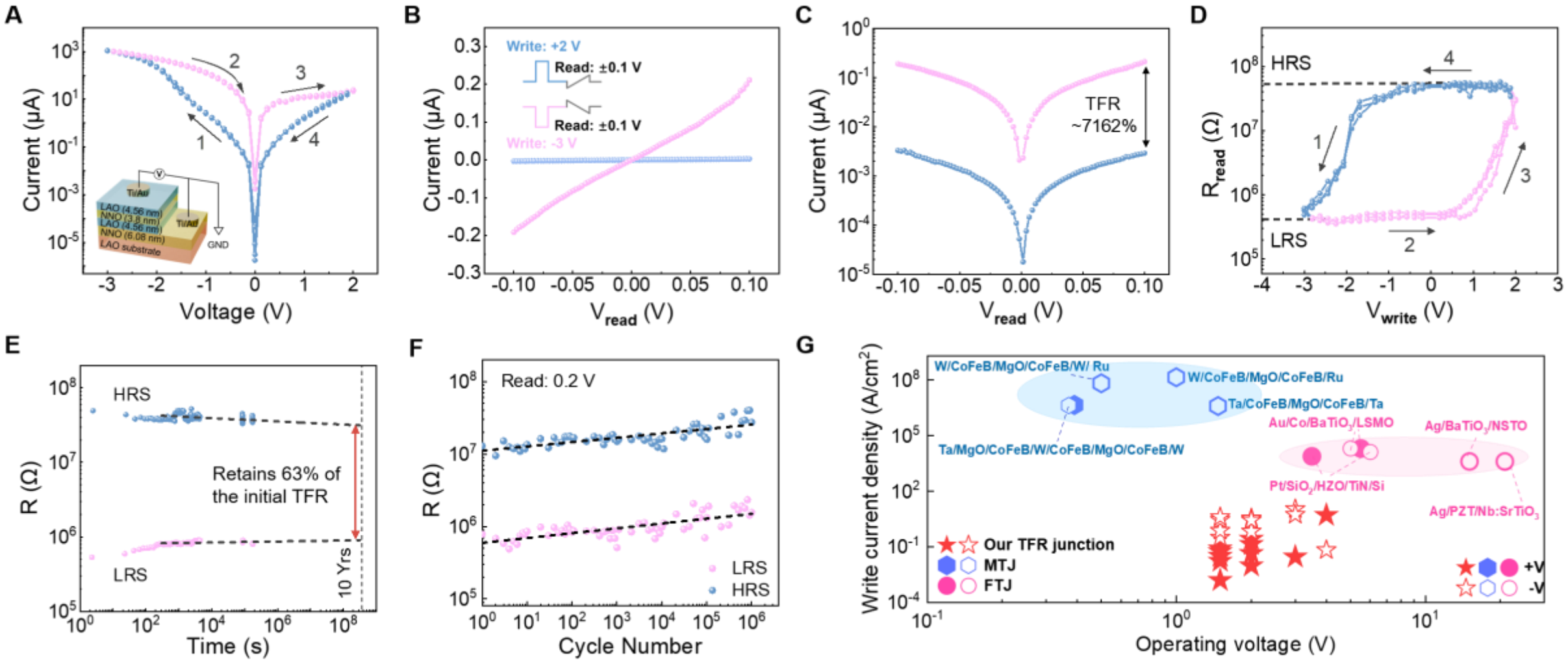

**Fig. 3. Bistable resistance states in a TFR junction. (A)** Typical *I-V* hysteresis loop obtained at room temperature under the sweeping voltage, where the numbers and arrows indicate the sweeping sequence. The inset image shows a schematic of the electrical measurement through the TFR junction. **(B)** *I-V* characteristics of the junction under a read bias of ±0.1 V after +2 V (OFF) and −3 V (ON) write pulses. The inset images show the pulse sequence used for the ON/OFF state test. **(C)** The same characteristics as (B) with log scaling on the y-axis, giving a maximum TFR of 7,162 %. The proposed analytical model fits the experimental *I-V* curves of ON and OFF states well. **(D)** Tunneling resistance hysteresis loop as a function of write voltage, measured at a read voltage of 0.1 V. **(E)** Retention behavior of the TFR junction. **(F)** Endurance behavior of the TFR junction. **(G)** Benchmark of write current density against operating voltage for the junction of this work (red stars) and for representative magnetic tunnel junctions (blue hexagons) and ferroelectric tunnel junctions (pink circles) from the literature. Filled and open symbols denote positive and negative write voltage polarity.

## Ferroelectricity and correlated temperature-dependent resistance

The anomalous, barrier-thickness-independent ON state points to a transport mechanism beyond direct tunneling, and because the resistance of the new tunnel junction is set by the polarization configuration of its two metallic electrodes, any such mechanism must be grounded in a precise picture of the polar order itself. Establishing that picture is not routine: ferroelectricity in a metal is intrinsically unexpected, and the device contains two NNO layers whose distinct roles must be demonstrated rather than assumed. We therefore characterized the polar order systematically using independent probes, including local switching, macroscopic symmetry, and thermal stability, to constrain a transport model.

We first used piezoresponse force microscopy (PFM) to resolve the polarization states of the TFR junction. The oppositely polarized remanent ferroelectric domains can be electrically written using respective positive and negative biases through a conductive probe on the TFR junction (fig. S6, A to C). This local poling with positive and negative tip biases writes oppositely oriented domains separated by sharp walls that appear as amplitude minima, establishing that the polarization of these ferroelectric electrodes is electrically writable and nonvolatile. We then performed local spectroscopy-switching PFM on the TFR junction to acquire the ferroelectric hysteresis loop. As the bias passes the coercive voltage ($V_C$), the amplitude traces a butterfly loop while the phase reverses by approximately 180°, the signature of a complete polarization reversal (fig. S6D). Over the same voltage range, the thick $NdNiO_3$ layer alone shows no polarization switching behavior (fig. S6E), which may be attributable to its higher coercive voltage rather than a lack of polar order, and is consistent with the designed asymmetry in which the thin layer acts as the switchable free electrode and the thick layer as a pinned reference.

To verify the polar order macroscopically and independently of any tip-induced artifact, we used the polarization-resolved optical second-harmonic generation (SHG) method (fig. S7), which is forbidden by electric-dipole selection rules in a centrosymmetric crystal and therefore directly probes broken inversion symmetry without contact. Its twofold rotational anisotropy obtained from the TFR junction (fig. S7B) is consistent with the $C_{2v}$ polar point-group symmetry of metallic ferroelectric $NdNiO_3$ films(*12*). Temperature-dependent polarimetry locates the Curie temperature $T_C \approx 150$℃, above which the SHG signal vanishes (Fig. 4A), marking a polar-to-nonpolar transition that restores inversion symmetry. A $T_C$ well above the operating temperature supports stable room-temperature operation and distinguishes $NdNiO_3$ from polar metals such as $LiOsO_3$, whose order appears only far below ambient temperature(*22*).

The temperature dependence of the TFR was subsequently assessed at elevated temperatures (Fig. 4B). The OFF-state resistance remains nearly constant as temperature increases, whereas the ON-state resistance rises gradually, resulting in an overall monotonic reduction in TFR. This behavior is inconsistent with thermally activated ionic conduction, which would instead decrease resistance at higher temperatures due to increased ionic mobility. The observed trend therefore strongly supports an intrinsic ferroelectric switching mechanism rather than ion-movement-initiated resistive switching. Crucially, the temperature dependence of the TFR closely mirrors that of the polar order itself: once each quantity is normalized to its room-temperature value, the TFR and the SHG of the junction fall on the same curve as the SHG, DC *I-V*, and PFM signatures of ferroelectricity measured on bare $NdNiO_3$ films in our previous work (*10*) (Fig. 4C). The TFR is almost completely suppressed near $T_C$ (Fig. 4, A and C), indicating that the resistance contrast disappears precisely where the ferroelectricity disappears. These results suggest a strong correlation between the resistance states and the ferroelectricity of $NdNiO_3$ electrodes.

Together, PFM, SHG, and temperature-dependent transport measurements provide a consistent, mutually corroborating account of the polar order across complementary length scales and via physically distinct mechanisms: a robust, switchable, room-temperature ferroelectric polarization carried predominantly by the functional ferroelectric electrode, with the symmetry and thermal stability required for nonvolatile operation. This characterization establishes the physical premises, two switchable polarization configurations, a defined polar symmetry, and a pinned/free electrode pair, on which the transport mechanism is constructed.

Before attributing the switching to polarization, we exclude the conventional resistive-switching mechanisms. Filamentary or electrochemical-metallization switching is excluded on three independent grounds. First, the junction requires no electroforming step and shows no compliance-limited, abrupt SET transition, both hallmarks of filament formation(*23, 24*). Second, the switching is affirmatively tied to ferroelectric order: the coercive voltages of the resistance loops (+1 V and −2 V, Fig. 3D) coincide with those of the local polarization loops measured by switching-spectroscopy PFM (fig. S6D), and the resistance contrast collapses on heating toward $T_C \approx 150$°C (Fig. 4, A and C), vanishing where the polarization itself vanishes. Third, a junction built from a chemically unrelated van der Waals ferroelectric metal, $WTe_2$ ($WTe_2/hBN/WTe_2$, fig. S8), reproduces the bistable resistance switching (TFR ≈ 1,500%), indicating that the effect follows from the device architecture rather than the defect chemistry of a particular oxide. Thermally activated ionic conduction is excluded by the temperature dependence discussed above (Fig. 4A). Taken together, these tests establish that the two resistance states correspond to the two polarization configurations of the electrode pair, rather than to any extrinsic conduction process.

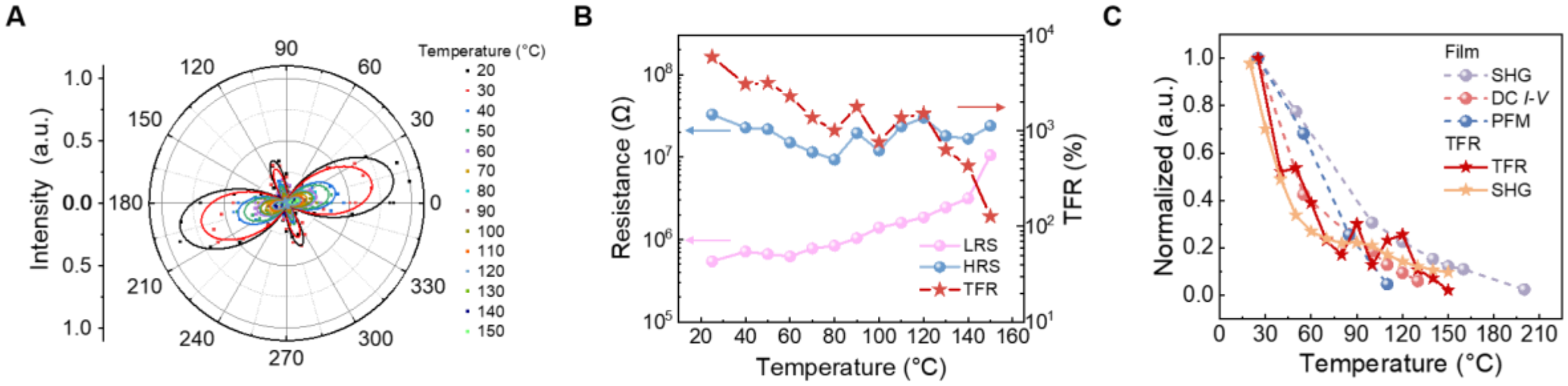

**Fig. 4. Ferroelectric origin of the resistance contrast. (A)** Temperature-dependent SHG intensity of the p-polarized component measured on the TFR junction from 20°C to 150°C. The twofold anisotropy is consistent with $C_{2v}$ polar symmetry, and its amplitude vanishes near $T_C$. **(B)** Temperature-dependent LRS, HRS, and TFR. The TFR decreases monotonically and collapses as $T_C$ is approached. **(C)** Comparison of the temperature-dependent TFR and the SHG of the junction with the SHG, DC *I-V*, and PFM data reported for $NdNiO_3$ films in ref. 12. Normalization is based on the room-temperature value of each quantity. These data confirm inversion-symmetry breaking in the TFR heterostructure and a well-defined $T_C$ near 150°C.

The performance of the TFR junction can be well explained qualitatively by our analytical model (Fig. 1D and supplementary text), where the interfacial local charge of the metallic ferroelectric sets the potential, and the relative polarization of the electrodes selects the transport regime. The antiparallel configuration leads to the ON state via resonant tunneling, while the parallel configuration yields the OFF state via direct tunneling. This mechanism lifts a trade-off intrinsic to conventional resistive memories: because the ON state is carried by a resonant channel rather than by thin-barrier leakage, a large ON/OFF ratio coexists with a high absolute ON current. That, in turn, should relax the sense-amplifier requirements and enable faster, lower-latency read-out than traditional memories whose ratio depends on suppressing the ON current. This picture also implies that the resonant enhancement is not strictly confined to a junction with two metallic ferroelectric electrodes. In principle, a single switchable $NdNiO_3$ electrode should suffice to produce two resistance states, provided its counter-electrode forms the extended barrier state for one polarization orientation and not for the other. To test this, we replaced the top $NdNiO_3$ layer with a non-ferroelectric Ti/Au electrode (fig. S9). The resulting junction still exhibits two well-defined remanent states, confirming that polarization reversal of a single $NdNiO_3$ electrode is enough to gate the barrier and switch the resistance. The TFR, however, is reduced to ~5,600%. With only one polar interface, the barrier may not be tuned between the fully symmetric (resonant) and strongly asymmetric (tunneling) limits, so the extended state is neither as completely formed nor as completely destroyed. These results are consistent with the proposed mechanism and show that two ferroelectric electrodes, by modulating both interfaces in concert, are essential to maximize the resonant contrast and hence the device performance.

# Conclusions

This work redefines what the electrode of a tunnel junction can be. For more than half a century, ferroelectricity and metallic conduction were treated as mutually exclusive in a single material, and tunnel devices were built either around a passive polar barrier or an active magnetic metal. By placing the ferroelectric order inside the metallic electrode, the TFR junction collapses that division: the carrier of information and the carrier of current become one, and the device state is set not by what fills the barrier but by how two conducting ferroelectrics are arranged across it. Because resistance is now primarily governed by the relative configuration of two switchable, conducting order parameters, the same architecture opens a barely touched design space, including multi-state cells, electrically reconfigurable logic, and coupling to the spin, orbital, and correlated-electron degrees of freedom that perovskite nickelates and the wider family of ferroelectric metals natively carry.

What turns this concept into a candidate technology is that its requirements are now defined at the level of a material class rather than a single compound. The TFR junction requires only an electrode that is both metallic and ferroelectric-switchable at room temperature. $NdNiO_3$ is the first perovskite to meet that bar, but it need not be the last, and the search space, such as correlated oxides, van der Waals metals, and engineered polar interfaces, is broad enough to contain a silicon-compatible candidate, just as the magnetic tunnel junction found its industrial host not in its first materials but in CoFeB/MgO. What remains are engineering tasks, such as integration on silicon, lateral scaling while preserving the pinned/free asymmetry and the ON/OFF window, nanosecond switching, and statistical control of endurance and uniformity, none of which we expect to pose a fundamental barrier. By establishing that metallic ferroelectric order can serve as the active element of a working device, this work converts a long-standing question in condensed-matter physics into an engineering roadmap toward the dense, low-power electronics in which switchable conducting orders, drawn from a materials family only beginning to be explored, carry and process information at the scale the AI era demands.